\documentclass[aip,jcp,reprint,amsmath,amssymb]{revtex4-2}

\usepackage{graphicx}
\usepackage{url}
\graphicspath{{figures/}}
\usepackage{dcolumn}
\usepackage{bm}
\usepackage{xcolor}
\usepackage{multirow}

\newcommand{\ket}[1]{\left|#1\right>}

\newcommand{\braket}[2]{\left< #1\vphantom{#2}\right. \left|#2\vphantom{#1}\right>}
\newcommand{\sandwich}[3]{\left< #1\vphantom{#2}\vphantom{#3}\right|\left. #2 \vphantom{#1}\vphantom{#3} \right. \left| #3 \vphantom{#1}\vphantom{#2}\right>}
\newcommand{\opr}[1]{{\hat{#1}}}
\newcommand{\sixj}[6]{\begin{Bmatrix}#1&#2&#3\\#4&#5&#6\end{Bmatrix}}

\newcommand{\muEh}{\ensuremath{\,\mu E_\mathrm{h}}}
\newcommand{\mEh}{\ensuremath{\,\mathrm{m}E_\mathrm{h}}}

\begin{document}

\title{Excitonic renormalization for large correlated fragments: spin adaptation and selected configuration interaction fragment states}

\author{Marco Bauer}
\email[]{mmbau@kth.se}
\affiliation{Division of Theoretical Chemistry and Biology, KTH Royal Institute of Technology, SE-100 44 Stockholm, Sweden}

\date{\today}

\begin{abstract}
\noindent
Excitonic renormalization (XR) describes a molecular system in the product basis of correlated states of its isolated
fragments, built in absolutely localized orbitals, and recovers their interaction from fragment transition densities in
an expansion in the inter-fragment orbital overlap and inter-fragment integrals.
This is very attractive for weakly bound systems, because it decomposes the system in a chemically intuitive way, which not only leads to computations in much smaller bases, but also makes their interpretation in terms of fragment-local contributions straightforward.
So far, XR has been limited to fragments whose transition densities
could be stored explicitly. This limitation is lifted in three steps. First, XR is spin adapted, such that
the fragment densities are replaced by reduced fragment densities in spatial orbitals, coupled by Wigner coefficients. Second, the fragment states are taken from a spin-adapted
(selected) configuration interaction (CI), and the contractions of their transition densities are evaluated inside the CI engine without forming the densities. Third, the fragment states are optimized by
a Davidson procedure on an embedded XR problem.
For a tetracene tetramer
(40,40) system, it gives the triplet-pair excitation energies within 1--11\,meV of an extrapolated DMRG
reference in less than an hour, closer to it and faster than tensor-product selected CI, and at a tenth of the cost of
DMRG. Applications to metal complexes reveal the robustness and accuracy of the method for more challenging systems.
\end{abstract}

\maketitle

\section{\label{sec:intro}Introduction}

Many open questions of molecular science concern systems built from a few strongly correlated units that interact
comparatively weakly. Triplet pairs in singlet fission,\cite{Smith.2010, Casanova.2018} exchange-coupled metal ions and
radicals in molecular magnets\cite{Kahn.1993, Malrieu.2014} and between molecular spin qubits,\cite{GaitaArino.2019}
polynuclear cofactors,\cite{Kurashige.2013,
Sharma.2014} neighboring molecules in organic semiconductors and aggregates,\cite{Coropceanu.2007, Hestand.2018} and the
metal-centered, ligand-centered and charge-transfer states of photosensitizers.\cite{Wenger.2018, Chabera.2017} Each unit requires a multireference treatment with a sizeable active space, and
the combined active space quickly exceeds what even density-matrix renormalization group (DMRG),\cite{White.1992,
Chan.2011} selected configuration interaction (SCI)\cite{Huron.1973, Holmes.2016, Sharma.2017} or full CI quantum Monte
Carlo\cite{Booth.2009} can handle, because a determinant expansion has to write out the product of the fragment wave
functions explicitly.

Fragment-based methods work in a basis of products of fragment states instead, at roughly the sum, instead of the product, of the fragment costs,
plus pairwise couplings, but they compromise on how the fragments and their interaction are represented. Active-space
decomposition (ASD)\cite{Parker.2013, Parker.2014} computes the monomer states in orbitals orthogonalized over the dimer,
so that the inter-fragment overlap, and with it the Pauli repulsion and the overlap contributions to exchange and charge
transfer, is absorbed into orthogonalization tails rather than described as such. The localized active space
methods\cite{Hermes.2019, Pandharkar.2022} optimize every fragment in the mean field of the reference states of the
others (LASSCF) before coupling product states (LASSI). The fragment states thus respond to an averaged partner rather
than to the partner states they are coupled with, and quantitative accuracy requires many fragment states. Tensor-product
selected CI (TPSCI)\cite{Abraham.2020, Braunscheidel.2023} is bound to well-localized orthonormal orbitals, so the more
strongly the clusters overlap, the more cluster states and tensor products are needed. In all of these methods the
fragment states depend on the supersystem. Absolutely localized orbitals\cite{Stoll.1980, Khaliullin.2006} keep the
states of the isolated fragments, but they are not orthogonal between fragments. Nonorthogonal CI
(NOCI)\cite{Thom.2009, Sundstrom.2014} handles such a basis exactly, also with multiconfigurational fragment wave
functions,\cite{Havenith.2012} but it evaluates every matrix element for all pairs of determinants,
which reintroduces the product structure of the supersystem expansion and therefore restricts it to compact fragment wave
functions.

Excitonic renormalization (XR)\cite{Dutoi.2019, Liu.2019, Bauer.2024, Bauer.2025} keeps the absolutely localized
orbitals without these drawbacks. The Hamiltonian is resolved in the antisymmetrized product basis of correlated states
of the \textit{isolated} fragments, which span several charge sectors, and its matrix elements are contractions of
fragment-local transition densities with biorthogonalized integrals, so that the cost depends on the numbers of fragment states
and orbitals, not on the length of their CI expansions. The overlap enters through a systematically improvable expansion
of the overlap operator, XR[$n$],\cite{Bauer.2024} and the fragment states are optimized for the target states of the
supersystem in the space of the actual partner states rather than in a mean field.\cite{Bauer.2025} The convergence
of the series along the binding curve of the beryllium dimer is shown in the companion paper.\cite{PaperB} These
studies were restricted to Be$_2$, with FCI fragment states in a spin-orbital basis and all transition densities stored
explicitly.

These restrictions are removed here. XR[$n$] requires transition densities with up to $4+n$ field operators per
fragment. Stored explicitly, already a single six-operator spin channel, the 3-particle reduced density matrix (RDM) for instance, occupies more than 200\,GB for 20 states
and 20 orbitals for a single charge sector. A cumulant reconstruction\cite{Mazziotti.1998, Zgid.2009} is not available for transition densities (Sec.~\ref{sec:cumulant}).
However, if the density tensors are decomposed,\cite{Ugandi.2023} the contractions of the exact densities with the integrals can be evaluated inside the CI engine, which never forms the densities.
(i) Therefore, XR is spin-adapted, which reduces the numbers of fragment and supersystem states by the
spin multiplicity, replaces spin orbitals by spatial orbitals, and enables a configuration-state function (CSF) based CI engine.
(ii) The fragment states can then be taken from the spin-adapted heat-bath CI\cite{Holmes.2016} of
\textsc{hummr},\cite{Ugandi.2023b} whose genealogical CSF basis and recursive coupling coefficients\cite{Ugandi.2023} yield
the contractions directly, and which, unlike DMRG,\cite{Zhai.2023} provides the densities between arbitrary states of all
charge and spin sectors from one configuration space per sector.
(iii) This procedure enables the substitution of the gradient-based fragment solver of Ref.~\onlinecite{Bauer.2025}, which is affordable for
small CI spaces only, by a Davidson procedure in which one fragment is described by its complete selected CSF space embedded in the state space of the other fragment.

\section{\label{sec:theory}Theory}

\subsection{\label{sec:recap}Recapitulation of excitonic renormalization}

The notation follows Refs.~\onlinecite{Bauer.2024, Bauer.2025}. The supersystem is described in the antisymmetrized
tensor-product basis
\begin{eqnarray}
\label{eq:xr_basis}
    \ket{\Psi_I} = \ket{\psi_{i_1}\psi_{i_2}\cdots\psi_{i_N}} ,
\end{eqnarray}
where $\ket{\psi_{i_m}}$ is a correlated state of the isolated fragment $m$, built in absolutely localized orbitals of
that fragment, and $I = (i_1, \ldots, i_N)$. The fragment states span several charge sectors, so that charge-transfer
configurations are naturally part of the basis. Since the orbitals of different fragments overlap, the basis is not orthonormal.
Restricting the fragment states to model sets (indicated by a tilde) and applying the orthogonal projector onto the model
space gives the Hermitian XR Hamiltonian\cite{Bauer.2024}
\begin{equation}
\label{eq:h_mat_elem_transform}
    \sandwich{\bar{\Psi}^{\tilde{I}}}{\opr{\mathcal{H}}}{\Psi_{\tilde{J}}}
    = \sum_{\tilde{K}} \bar{\mathbf{S}}^{\tilde{I}\tilde{K}} \sandwich{\Psi_{\tilde{K}}}{\opr{\mathcal{H}}}{\Psi_{\tilde{J}}} = (\bar{\mathbf{S}} \tilde{\mathbf{H}})_{\tilde{I}\tilde{J}} ,
\end{equation}
with $\bar{\mathbf{S}} = \mathbf{S}^{-1}$ referring to the inverse of the overlap matrix of the model product states. Both
$\mathbf{S}$ and $\tilde{\mathbf{H}}$ are evaluated through the
overlap operator,
\begin{equation}
\label{eq:insert_s_operator}
    \tilde{H}_{\tilde{K}\tilde{J}} = \sandwich{\Psi^{\tilde{K}}}{\opr{S}\opr{\mathcal{H}}}{\Psi_{\tilde{J}}} , \qquad
    S_{\tilde{I}\tilde{K}} = \sandwich{\Psi^{\tilde{I}}}{\opr{S}}{\Psi_{\tilde{K}}} ,
\end{equation}
which is expanded in the deviation $\boldsymbol{\sigma} = \mathbf{s} - \mathbf{1}$ of the orbital overlap matrix
$\mathbf{s}$ from the identity,
\begin{eqnarray}
\label{eq:Spractical}
    \opr{S}
    &=& 1 + \sum_{pq} \sigma_{pq} \, \opr{c}_p \opr{a}^q
    + \frac{1}{2} \sum_{pqrs} \sigma_{pq} \sigma_{rs} \, \opr{c}_p \opr{c}_r \opr{a}^s \opr{a}^q ~+~ \cdots \nonumber \\
    &=& \opr{S}^{[0]} + \opr{S}^{[1]} + \opr{S}^{[2]} ~+~ \cdots .
\end{eqnarray}
Here $\opr{c}_p$ and $\opr{a}^p$ are the creation and annihilation operators of the biorthogonal molecular orbital (MO) bases
$\{\ket{\chi_p}\}$ and $\{\ket{\chi^p}\}$. XR[$n$] denotes the method in which $\opr{S}$ is truncated after
$\opr{S}^{[n]}$, consistently in $\mathbf{S}$ and $\tilde{\mathbf{H}}$. With orthonormal orbitals within every fragment,
the diagonal blocks of $\boldsymbol{\sigma}$ vanish, and every term of $\opr{S}^{[k]}\opr{\mathcal{H}}$ becomes a
\textit{diagram}: a contraction of one transition-density tensor per fragment,
\begin{equation}
\label{eq:density}
    \rho_{p_m \cdots q_m}^{r_m \cdots s_m}
    = \sandwich{\psi_{i_m}}{\opr{a}^{\dagger}_{p_m} \cdots \opr{a}^{\dagger}_{q_m} \opr{a}_{r_m} \cdots \opr{a}_{s_m}}{\psi_{j_m}} ,
\end{equation}
with $k$ off-diagonal blocks of $\boldsymbol{\sigma}$ and, for $\tilde{\mathbf{H}}$, one biorthogonalized integral
\begin{equation}
\label{eq:og_ints}
    h^p_q = \sandwich{\chi^p}{\opr{h}}{\chi_q} , \qquad
    v^{pq}_{rs} = \tfrac{1}{4}\sandwich{\chi^p\chi^q}{\opr{v}}{\chi_r\chi_s} .
\end{equation}
For XR[0] and two fragments, the dimer diagrams are\cite{Bauer.2024}
\begin{eqnarray}
    \label{eq:h12}
    \langle h^{1}_{2} \rangle &=& (-1)^{n_{j_1}}  \rho_{p_1} \, \rho^{q_2} \, h^{p_1}_{q_2} , \\
    \label{eq:v1212}
    \langle v^{12}_{12} \rangle &=& 4\, \rho_{p_1}^{r_1} \, \rho_{q_2}^{s_2} \, v^{p_1 q_2}_{r_1 s_2} , \\
    \label{eq:v1121}
    \langle v^{11}_{21} \rangle &=& 2 (-1)^{n_{j_1}}  \rho_{p_1 q_1}^{s_1} \, \rho^{r_2} \, v^{p_1 q_1}_{r_2 s_1} , \\
    \label{eq:v1211}
    \langle v^{12}_{11} \rangle &=& 2(-1)^{n_{j_1}} \rho_{p_1}^{s_1 r_1} \, \rho_{q_2} \, v^{p_1 q_2}_{r_1 s_1} , \\
    \label{eq:v1122}
    \langle v^{11}_{22} \rangle &=& \rho_{p_1 q_1} \, \rho^{s_2 r_2} \, v^{p_1 q_1}_{r_2 s_2} ,
\end{eqnarray}
plus their counterparts with the fragments exchanged, where $n_{j_m}$ is the number of electrons in the ket state of
fragment $m$, repeated indices are summed and the state indices of the densities are suppressed. Every additional order
of $\opr{S}$ adds one $\boldsymbol{\sigma}$ and one field operator to the density of each fragment it connects, so that
XR[$n$] requires densities with up to $4+n$ operators.

The numerical results of Refs.~\onlinecite{Bauer.2024, Bauer.2025} established that the series converges rapidly for
weakly overlapping fragments and that fragment model spaces of a few tens of states suffice. The convergence of the
series and its breakdown for strongly overlapping orbital pairs are analyzed in a companion paper,\cite{PaperB} which
also introduces an exact treatment of the strongly overlapping pairs. The present work focuses on making each term of the series
computable for large fragment active spaces.

\subsection{\label{sec:cumulant}Why the transition densities cannot be reconstructed from cumulants}

The densities of Eq.~\eqref{eq:density} with five and six operators dominate the cost of XR[1] and XR[2]. For reduced
density matrices ($\psi_{i_m} = \psi_{j_m}$), the higher densities are routinely approximated by a cumulant expansion in
terms of the lower ones.\cite{Mazziotti.1998, Zgid.2009} This expansion is exact for a single determinant, by Wick's
theorem, and the neglected higher cumulants are of the size of the correlation beyond it, which is why the approximation
works reasonably there, although even there it degrades multireference perturbation theory.\cite{Zgid.2009} For a
transition density between two different, orthogonal states no such limit exists. The generalized Wick theorem for
transition densities between two determinants $\Phi_i$ and $\Phi_j$ factorizes them into transition one-particle
densities normalized by the overlap $\braket{\Phi_i}{\Phi_j}$, which vanishes for orthogonal determinants. A
determinant differing from another by an excitation of rank $r$ has vanishing transition densities of all particle ranks
below $r$ and nonzero ones from rank $r$ on. The information in, e.g., a three-particle transition density between such
determinants is thus entirely ``connected'' and cannot be reconstructed from its lower-rank counterparts, even in the
uncorrelated limit. XR, however, requires precisely the transition densities between all pairs of model states, which are
orthogonal by construction, and in all charge sectors, in which the lower-rank densities of the same pair of states often
vanish identically. The densities therefore have to be evaluated exactly, which, for large fragment active spaces, is
only affordable if they are never stored (Sec.~\ref{sec:hummr}).

\subsection{\label{sec:spin}Spin adaptation}

In the non-relativistic limit, the one- and two-electron integrals are spin free,
\begin{equation}
\label{eq:spinfree}
    o^{p\tau_p}_{q\tau_q} = o^{p}_{q}\,\delta_{\tau_p\tau_q}, \qquad
    o^{p\tau_p, q\tau_q}_{r\tau_r, s\tau_s} = o^{pq}_{rs}\,\delta_{\tau_p\tau_r}\delta_{\tau_q\tau_s} ,
\end{equation}
for $o = h, v, \sigma$, where $\tau$ denotes the spin projection of a spin orbital and $p, q, r, s$ now denote spatial
orbitals. Hence, $\opr{S}$, $\opr{\mathcal{H}}$ and $\opr{S}\opr{\mathcal{H}}$ are spin scalars, and it is natural to
replace the product basis of Eq.~\eqref{eq:xr_basis} by the spin-coupled basis $\{\ket{\Psi_I(S, M)}\}$, in which the
fragment states are spin eigenfunctions $\ket{\psi_{i_m}; S_{i_m} M_{i_m}}$ and are coupled to the total spin $S$ and
projection $M$. Since the coupling only introduces scalars in the form of Clebsch--Gordan (CG) coefficients, the biorthogonal machinery
of Sec.~\ref{sec:recap} is unaffected.\cite{Bauer.2024} What has to be derived is the form of a diagram in this basis.

\subsubsection{Diagrams as products of fragment spin tensors}
Consider a diagram of two fragments. After the spin sums of Eq.~\eqref{eq:spinfree} are carried out, its operator part
is a sum over spins of a product of a string of spin-orbital field operators on fragment 1 and one on fragment 2. Each
string can be coupled to spherical tensor operators $\opr{W}^{(k)}_{m,q}$ of rank $k$, built from the creators
$\opr{a}^\dagger_{p\tau}$ and the corresponding spherical annihilators
$\tilde{a}_{p\tau} = (-1)^{\frac12-\tau}\opr{a}_{p,-\tau}$,
where the phase factor ensures the spherical symmetry.\cite{Helgaker.2000}
Because the total operator is a scalar, only the scalar coupling of two tensors of equal rank survives,
\begin{equation}
\label{eq:diagram_tensor}
    \sum_{\text{spins}} \opr{O}_1 \opr{O}_2
    = \sum_{k} \gamma_k \left[\opr{W}^{(k)}_1 \otimes \opr{W}^{(k)}_2\right]^{(0)}_0 ,
\end{equation}
with the scalar coupling
\begin{equation}
\label{eq:scalar_coupling}
    \left[\opr{W}^{(k)}_1 \otimes \opr{W}^{(k)}_2\right]^{(0)}_0
    = \sum_{q=-k}^{k} \braket{kq;k,-q}{00}\,\opr{W}^{(k)}_{1,q}\,\opr{W}^{(k)}_{2,-q} ,
\end{equation}
where the numbers $\gamma_k$ follow from recoupling the spins $\tfrac12$ of the field operators and depend only on
the structure of the diagram. Note that the
rank $k$ is not fixed by the diagram, but runs over all values allowed by the number of operators on each fragment. For
example, for Eq.~\eqref{eq:v1122} with two creators on one fragment and two annihilators on the other fragment,
expressing the annihilators by spherical annihilators, $\opr{a}_{p\tau} = (-1)^{\frac12+\tau}\tilde{a}_{p,-\tau}$, gives
\begin{equation}
\label{eq:v1122_spin}
    \sum_{\tau\tau'} \opr{a}^\dagger_{p\tau}\opr{a}^\dagger_{q\tau'}\,\opr{a}_{s\tau'}\opr{a}_{r\tau} = \sum_{\tau\tau'}(-1)^{1+\tau+\tau'}\opr{a}^\dagger_{p\tau}\opr{a}^\dagger_{q\tau'}\tilde{a}_{s,-\tau'}\tilde{a}_{r,-\tau} .
\end{equation}
The two creators on fragment 1 and the two spherical annihilators on fragment 2 are now coupled separately to the pair
operators
\begin{align}
\label{eq:pair_ops}
    \opr{A}^{\dagger(k)}_{pq,\kappa}
    &= \sum_{\tau\tau'}\braket{\tfrac12\tau;\tfrac12\tau'}{k\kappa}\,\opr{a}^\dagger_{p\tau}\opr{a}^\dagger_{q\tau'} , \\
    \tilde{\opr{A}}^{(k)}_{sr,\kappa}
    &= \sum_{\tau\tau'}\braket{\tfrac12\tau';\tfrac12\tau}{k\kappa}\,\tilde{a}_{s\tau'}\tilde{a}_{r\tau} ,
\end{align}
with $k \in \{0, 1\}$. Inverting these relations gives
\begin{align}
    \opr{a}^\dagger_{p\tau}\opr{a}^\dagger_{q\tau'} &= \sum_{k\kappa}\braket{\tfrac12\tau;\tfrac12\tau'}{k\kappa}\,
        \opr{A}^{\dagger(k)}_{pq,\kappa} , \\
    \tilde{a}_{s,-\tau'}\tilde{a}_{r,-\tau} &= \sum_{k'\kappa'}\braket{\tfrac12,-\tau';\tfrac12,-\tau}{k'\kappa'}\,
        \tilde{\opr{A}}^{(k')}_{sr,\kappa'} \nonumber \\
        &= \sum_{k'\kappa'}\braket{\tfrac12\tau;\tfrac12\tau'}{k',-\kappa'}\,\tilde{\opr{A}}^{(k')}_{sr,\kappa'} ,
\end{align}
where the last step uses the symmetries of the CG coefficients.
Inserted into Eq.~\eqref{eq:v1122_spin}, with $\tau + \tau' = \kappa$
in the phase, the sum over $\tau\tau'$ of the two CG coefficients gives $\delta_{kk'}\delta_{\kappa,-\kappa'}$, so that
\begin{multline}
\label{eq:v1122_pairs}
    \sum_{\tau\tau'} \opr{a}^\dagger_{p\tau}\opr{a}^\dagger_{q\tau'}\,\opr{a}_{s\tau'}\opr{a}_{r\tau} \\
    = \sum_{k=0}^{1}\sum_{\kappa=-k}^{k}(-1)^{1+\kappa}\,\opr{A}^{\dagger(k)}_{pq,\kappa}\tilde{\opr{A}}^{(k)}_{sr,-\kappa} .
\end{multline}
Finally, $\braket{k\kappa;k,-\kappa}{00} = (-1)^{k-\kappa}/\sqrt{2k+1}$ turns the sum over $\kappa$ into the scalar
coupling of Eq.~\eqref{eq:scalar_coupling},
\begin{multline}
\label{eq:v1122_coupled}
    \sum_{\tau\tau'} \opr{a}^\dagger_{p\tau}\opr{a}^\dagger_{q\tau'}\,\opr{a}_{s\tau'}\opr{a}_{r\tau} \\
    = \sum_{k=0}^{1} (-1)^{1-k}\sqrt{2k+1}\,
      \left[\opr{A}^{\dagger(k)}_{pq} \otimes \tilde{\opr{A}}^{(k)}_{sr}\right]^{(0)}_0 .
\end{multline}
Hence, both the singlet ($k=0$) and the
triplet ($k=1$) pair contribute, yielding a prefactor of $\gamma_k = (-1)^{1-k}\sqrt{2k+1}$ for this diagram. The rank-0
pair operator is symmetric and the rank-1 pair operator antisymmetric under the exchange of the spatial indices
$p \leftrightarrow q$. The coefficients $\gamma_k$ of all other diagrams follow in the same way.

\subsubsection{Wigner--Eckart theorem}
In principle this already yields computable working equations, but since the working equations are to be interfaced with a decomposed density formulation,\cite{Ugandi.2023} the same conventions need to be applied here as well.
This requires applying the Wigner--Eckart theorem in the stretched convention, i.e.\ $M_{i_m} = S_{i_m}$,\cite{Edmonds.1957, Sharma.2012} which reduces the number of density tensors to build and to contract as well.
With the reduced matrix elements as
\begin{multline}
\label{eq:cg_convention}
    \sandwich{\psi_{i_m}; S_{i_m} M_{i_m}}{\opr{W}^{(k)}_{m,q}}{\psi_{j_m}; S_{j_m} M_{j_m}} \\
    = \braket{S_{j_m}M_{j_m}; kq}{S_{i_m}M_{i_m}}\;\rho^{(k)}_{i_m j_m} ,
\end{multline}
the matrix element of the scalar operator of Eq.~\eqref{eq:diagram_tensor} between coupled dimer states is
\begin{multline}
\label{eq:sixj_result}
    \sum_{\text{spins}} \sandwich{\psi_{i_1}\psi_{i_2}; (S_1S_2)SM}{\opr{O}_1 \opr{O}_2}{\psi_{j_1}\psi_{j_2}; (S_1'S_2')SM} \\
    = \sum_k \gamma_k F_k(S)\,\rho^{(k)}_{i_1j_1}\,\rho^{(k)}_{i_2j_2} ,
\end{multline}
with the spin factor
\begin{equation}
\label{eq:Fk}
    F_k(S) = (-1)^{S_1'+S_2+S+k}\sqrt{\frac{g_{S_1}g_{S_2}}{g_k}}\;
      \sixj{S_1}{S_1'}{k}{S_2'}{S_2}{S} ,
\end{equation}
where $g_x = 2x+1$ denotes the multiplicity of $x$.\cite{Edmonds.1957}
For $k=0$ the spin factor reduces to
$F_0(S) = \delta_{S_1S_1'}\delta_{S_2S_2'}$, which recovers the spin-free product of the two densities.
Inserting Eq.~\eqref{eq:sixj_result} into a spin-adapted diagram gives
\begin{equation}
\label{eq:spin_diagram}
    \langle o_t \rangle^{S}_{i_1i_2,j_1j_2} = \sum_k \gamma_k\,\zeta^t_k\,F_k(S)\; O^t_{12}\,\rho^{(k)}_{i_1j_1}\,\rho^{(k)}_{i_2j_2} ,
\end{equation}
where $O^t_{12}$ denotes the spatial integrals and overlap factors of the diagram $t$, $\zeta^t_k \in \{1, (-1)^{n_{j_1}}\}$ its fermionic phase, and the
contraction over the spatial orbital indices is the same as in the spin-orbital working
equations.\cite{Bauer.2024}

The stretched convention enters through Eq.~\eqref{eq:cg_convention}, where $M_{i_m} = S_{i_m}$ and
$M_{j_m} = S_{j_m}$ also determines $q = M_{i_m} - M_{j_m} = S_{i_m} - S_{j_m}$, so $q$ is fixed by the two states and
\begin{equation}
\label{eq:stretched}
    \rho^{(k)}_{i_mj_m} = \frac{\sandwich{\psi_{i_m}; S_{i_m}S_{i_m}}{\opr{W}^{(k)}_{m,q}}{\psi_{j_m}; S_{j_m}S_{j_m}}}
    {\braket{S_{j_m}S_{j_m}; kq}{S_{i_m}S_{i_m}}} .
\end{equation}
For a single annihilator between a doublet ket and a
singlet bra, for instance, $q = -\tfrac12$ and $\braket{\tfrac12\tfrac12;\tfrac12,-\tfrac12}{00} = 1/\sqrt2$, so that
$\rho^{(1/2)} = \sqrt2\,\sandwich{\psi_{i_m};00}{\tilde{a}_{-1/2}}{\psi_{j_m};\tfrac12\tfrac12}
= -\sqrt2\,\sandwich{\psi_{i_m};00}{\opr{a}_{\alpha}}{\psi_{j_m};\tfrac12\tfrac12}$.

\subsubsection{\label{sec:rank_bookkeeping}Additional rank restrictions}
The ranks that contribute to a diagram are restricted further by the structure of $\opr{\mathcal{H}}$. A
creation--annihilation pair that originates from the same one- or two-electron operator and lies on the same fragment
enters only spin-summed, i.e.\ through the singlet excitation operator
$\opr{E}_{pq} = \sum_\tau \opr{a}^\dagger_{p\tau}\opr{a}_{q\tau}$, since
\begin{equation}
    \opr{h} = \sum_{pq} h^p_q\,\opr{E}_{pq} , \qquad
    \opr{v} = \tfrac{1}{2}\sum_{pqrs} (pq|rs)\big(\opr{E}_{pq}\opr{E}_{rs} - \delta_{qr}\opr{E}_{ps}\big) .
\end{equation}
Such operator-local pairs are restricted to rank 0, whereas pairs in which one of the operators belongs to an overlap
factor $\boldsymbol{\sigma}$ are not. For instance, the three-operator density of Eq.~\eqref{eq:v1121} is required in XR[0]
only as $\opr{E}^{(0)}\otimes\tilde{a}^{(1/2)}$, while at higher orders, where an operator of the overlap factor joins the
string, the contribution $\opr{T}^{(1)}\otimes\tilde{a}^{(1/2)}$ with the rank-1 excitation operator
$\opr{T}^{(1)}_{pq,0} = \opr{a}^\dagger_{p\alpha}\opr{a}_{q\alpha} - \opr{a}^\dagger_{p\beta}\opr{a}_{q\beta}$ appears as well. Hence, the number of
rank-0-restricted pairs needs to be tracked besides the total rank for every density channel as well.
However, this restriction together with the stretched Wigner--Eckart convention and the fact that scalar couplings can only split into two tensors of equal rank require contracting only very few ranks at low XR orders.
Therefore, only very few additional densities are necessary, leading essentially to the full reduction by a factor of $2^x$ in both arithmetic and memory for a density with $x$ orbital indices, e.g.\ a factor of 64 for the most costly six-index transition densities of XR[2].
Another advantage is that the charge sectors are now further divided into multiplicity sectors, splitting the large state spaces into sector based sets, which can be contracted independently of each other. Finally, the number of transition density tensors that actually need to be computed can further be lowered by making use of the intra-fragment hermiticity, see Appendix~\ref{app:adjoints}.

\subsubsection{Lowered permutational symmetry}
The spin-orbital working equations make use of the antisymmetry of $v^{pq}_{rs}$ under the exchange of two indices,
which mixes the spins of the electrons. In the spin-free formulation this antisymmetry is lost for the inter-fragment
diagrams, and the exchange terms appear explicitly. In XR[0], Eqs.~\eqref{eq:v1212}--\eqref{eq:v1211} become
\begin{eqnarray}
    \langle v^{12}_{12} \rangle &=& 2\,\rho_{p_1}^{r_1}\,\rho_{q_2}^{s_2}\,\big(v^{p_1 q_2}_{r_1 s_2} - v^{p_1 q_2}_{s_2 r_1}\big) , \\
    \langle v^{11}_{21} \rangle &=& (-1)^{n_{j_1}}\rho_{p_1 q_1}^{s_1}\,\rho^{r_2}\,\big(v^{p_1 q_1}_{r_2 s_1} - v^{p_1 q_1}_{s_1 r_2}\big) , \\
    \langle v^{12}_{11} \rangle &=& (-1)^{n_{j_1}}\rho_{p_1}^{s_1 r_1}\,\rho_{q_2}\,\big(v^{p_1 q_2}_{r_1 s_1} - v^{q_2 p_1}_{r_1 s_1}\big) ,
\end{eqnarray}
where the densities now carry their ranks and the spin factors of Eq.~\eqref{eq:spin_diagram} are implied. The
gradients with respect to the fragment states,\cite{Bauer.2025} which the solver of Sec.~\ref{sec:solver} does not use
but which remain available, follow from the same diagrams with one density replaced by a density between a state and a
CSF, and need no further modification.

\subsubsection{More than two fragments}
In order to couple $N$ fragments at the two-fragment interaction level, the basis needs to be extended, since the pairs can couple via different intermediate spins.
Given three doublets, for instance, two doublets could either combine to a singlet or a triplet, which can both be combined with the third doublet to a doublet again.
Hence, the fragment spins and the total spin do not define the coupled state uniquely, and a coupling path $\Lambda = (S_{\le 2}, \ldots, S_{\le N-1})$ enters the basis, defining how the intermediate spins $S_{\le l}$ are successively coupled as
\begin{align}
\label{eq:successive}
    \ket{I; \Lambda SM} ={}& \sum_{M_1\cdots M_N}\,\prod_{l=2}^{N}
        \braket{S_{\le l-1}M_{\le l-1}; S_lM_l}{S_{\le l}M_{\le l}} \nonumber\\
    &\times\ket{\psi_{i_1}; S_1M_1}\cdots\ket{\psi_{i_N}; S_NM_N} .
\end{align}
Expressing the dimer contribution of the Hamiltonian $\opr{\mathcal{H}}_{mn}$ in this basis gives
\begin{multline}
\label{eq:nfrag}
    \sandwich{I; \Lambda SM}{\opr{\mathcal{H}}_{mn}}{J; \Lambda' SM}
    = \epsilon_{mn}\prod_{l \ne m,n}\delta_{i_lj_l} \\
    \times\sum_{S_{mn}} R_{S_{mn}}(\Lambda, \Lambda')\, \sum_t \langle o_t \rangle^{S_{mn}}_{i_mi_n,j_mj_n} ,
\end{multline}
where $\epsilon_{mn} = (-1)^{\sum_{m<l<n} n_{j_l}}$ arises, like $\zeta^t_k$, for terms that transfer an odd number of electrons between $m$
and $n$, whose field operators on fragment $n$ pass the spectators between the two, with $n_{j_l}$ electrons each, and where
the spin factor
\begin{multline}
\label{eq:F_pair}
    R_{S_{mn}}(\Lambda, \Lambda') = \sum_{\Gamma}
        \braket{\Lambda S}{(S_mS_n)S_{mn}, \Gamma; S} \\
    \times\braket{(S_m'S_n')S_{mn}, \Gamma; S}{\Lambda' S}
\end{multline}
is the product of the recoupling coefficients that take the successively coupled spin functions of bra and ket to
those in which $m$ and $n$ are coupled first to $S_{mn}$, summed over the couplings $\Gamma$ of the spectators.
For an adjacent pair, $n = m+1$, only the step
in which $S_{m+1}$ joins needs to be recoupled, by a single $6j$ symbol.
The recoupling coefficient of the bra is
\begin{multline}
\label{eq:U_adjacent}
    U_{S_{mn}}(\Lambda) = (-1)^{S_{\le m-1}+S_m+S_{m+1}+S_{\le m+1}} \\
    \times\sqrt{g_{S_{\le m}}g_{S_{mn}}}\,
      \sixj{S_{\le m-1}}{S_m}{S_{\le m}}{S_{m+1}}{S_{\le m+1}}{S_{mn}} ,
\end{multline}
and $R_{S_{mn}}(\Lambda, \Lambda') = U_{S_{mn}}(\Lambda)\,U_{S_{mn}}(\Lambda')$, with the primed spins in the latter, provided that $\Lambda$ and $\Lambda'$ agree in all
intermediate spins except $S_{\le m}$, and zero otherwise (with $S_{\le 0} = 0$ and $S_{\le 1} = S_1$). For a
non-adjacent pair, fragment $n$ is first moved next to $m$ by one recoupling per spectator in between, so that
$R_{S_{mn}}$ becomes a sum over products of $6j$ symbols. The pair matrices of Eq.~\eqref{eq:spin_diagram} are thus the only quantities that involve
integrals and densities, and the spin coupling of the supersystem enters only through the precomputed factors
$R_{S_{mn}}$.

\subsection{\label{sec:hummr}Transition densities from a CSF-based selected CI}

\subsubsection{Spin-adapted operators}
The fragment states are expanded in genealogical (Yamanouchi--Kotani) CSFs,\cite{Pauncz.1979} as provided by the
spin-adapted heat-bath CI of \textsc{hummr}. The elementary operators are
\begin{align}
    \opr{W}^{(0)}_{pq,0} &= \opr{E}_{pq} = \opr{a}^\dagger_{p\alpha}\opr{a}_{q\alpha} + \opr{a}^\dagger_{p\beta}\opr{a}_{q\beta} , \nonumber\\
    \opr{W}^{(1)}_{pq,0} &= \opr{T}^{(1)}_{pq,0} = \opr{a}^\dagger_{p\alpha}\opr{a}_{q\alpha} - \opr{a}^\dagger_{p\beta}\opr{a}_{q\beta} , \nonumber\\
    \opr{W}^{(1)}_{pq,-1} &= \sqrt2\,\opr{a}^\dagger_{p\beta}\opr{a}_{q\alpha} , \qquad
    \opr{W}^{(1/2)}_{p,\pm1/2} \propto \opr{a}_{p\beta}, \opr{a}_{p\alpha} ,
\end{align}
from which all strings required by the diagrams are built by tensor products, e.g.\ the double annihilators
\begin{align}
    \tilde{\opr{A}}^{(0)}_{pq,0} &= \tfrac{1}{\sqrt2}\big(\opr{a}_{p\alpha}\opr{a}_{q\beta} - \opr{a}_{p\beta}\opr{a}_{q\alpha}\big) , \nonumber\\
    \tilde{\opr{A}}^{(1)}_{pq,0} &= -\tfrac{1}{\sqrt2}\big(\opr{a}_{p\alpha}\opr{a}_{q\beta} + \opr{a}_{p\beta}\opr{a}_{q\alpha}\big) .
\end{align}
The coupling coefficients of $\opr{E}_{pq}$, of the rank-1 operators $\opr{W}^{(1)}_{pq,\pm1}$ and of the single
annihilators follow the recursive scheme of Ugandi and Roemelt.\cite{Ugandi.2023} The operator $\opr{T}^{(1)}_{pq,0}$,
which does not occur in a spin-free Hamiltonian and is required here for the overlap factors, is new, see Appendix~\ref{app:t1}.

\subsubsection{Contractions instead of densities}
A diagram term between product states has the form
\begin{equation}
\label{eq:diagram_term}
    X^{t}_{ab,a'b'} = \sum_{IJ}\rho^{1,t}_{aa'}[I]\;V^{t}_{IJ}\;\rho^{2,t}_{bb'}[J] ,
\end{equation}
where $t$ labels the diagram and spin channel, $I$ and $J$ collect the orbital indices of the two densities and $V^t$ the
integral and overlap factors. Instead of forming $\rho^{1,t}$, the CI engine returns the precontraction
\begin{equation}
\label{eq:precontraction}
    K^{1,t}_{aa'}[J] = \sum_I \rho^{1,t}_{aa'}[I]\,V^t_{IJ}
    = \sum_{\mu\nu} c^{a}_{\mu}\Big(\sum_I C^{1,t}_{\mu\nu}[I]\,V^t_{IJ}\Big) c^{a'}_{\nu} ,
\end{equation}
which is evaluated like a $\sigma$ vector from the configuration connections and the coupling-coefficient matrices
$C^{1,t}_{\mu\nu}[I]$ shared between all CSFs $\mu, \nu$ of the same pair of configurations, block by block over the
intermediate configurations, without ever forming $\rho$. Here $c^a_\mu$ are the CSF coefficients of state $a$. The
precontractions keep at most three free orbital indices for XR[0] and XR[1], while XR[2] contains a few terms that require four free orbital indices.
The memory required now is that of the output and of the connections instead of
$N_\mathrm{states}^2 n_\mathrm{orb}^{4+x}$, where $x$ denotes the XR order.
Utilizing the decomposed structure of the (selected) CI transition densities this way is the final improvement that lowers the arithmetic and memory scaling to a point that XR[2] becomes applicable beyond model systems, as can be seen from Sec.~\ref{sec:results}.

\subsection{\label{sec:solver}Fragment-state optimization}

The fragment states are not fixed but optimized for the target states of the supersystem. The previous procedure\cite{Bauer.2025} is, however, only applicable to rather small systems, and the spin adaptation along with the $\sigma$ vector-like precontraction build allow for a much more straightforward procedure that does not require building actual derivatives and can be understood as a Hessian-like version of the previous gradient-only procedure. Therefore,
fragment 1 is expanded in its complete (selected) CSF space $\{\ket{\phi_\mu}\}$ while fragment 2 keeps its current model states
$\{\ket{\psi_b}\}$. The XR[0] problem in the basis $\ket{\phi_\mu\psi_b}$,
\begin{align}
\label{eq:heff}
    H^\mathrm{eff}_{\mu b,\nu b'} ={}& \sandwich{\phi_\mu}{\opr{H}_1}{\phi_\nu}\,\delta_{bb'} + \delta_{\mu\nu}\,(H_2)_{bb'} \nonumber\\
    &+ \sum_t\sum_I C^{1,t}_{\mu\nu}[I]\,K^{2,t}_{bb'}[I] ,
\end{align}
has only one CSF dimension, where $\opr{O}^1_{t,I}$ is the operator string of
diagram $t$ on fragment 1, $K^{2,t}$ the precontraction of fragment 2's densities and $C^{1,t}_{\mu \nu}[I] = \sandwich{\phi_\mu}{\opr{O}^1_{t,I}}{\phi_\nu}$. Now $\mathbf{C}^T\mathbf{H}^\mathrm{eff}\mathbf{C}$ is exactly the XR[0] Hamiltonian of the product
basis for the states $\mathbf{C}$ of fragment 1. The matrix $\mathbf{H}^\mathrm{eff}$ is never built, but instead, the Davidson procedure uses the $\sigma$
vector
\begin{equation}
    \sigma_{\mu b} = \sum_{\nu b'}H^\mathrm{eff}_{\mu b,\nu b'}\,x_{\nu b'} ,
\end{equation}
which applies the operator strings of fragment 1 to the trial vectors with a variant of the contraction kernel of
Eq.~\eqref{eq:precontraction} that leaves the bra side uncontracted, so it retains the CSF space. This yields the dimer contribution to the $\sigma$ vector as
\begin{equation}
    y^t_{\mu b}[x] = \sum_{\nu b'} \sum_I C^{1,t}_{\mu \nu}[I] K^{2,t}_{bb'}[I] x_{\nu b'} ,
\end{equation}
at about the cost of one Hamiltonian build per iteration, and its CSF-diagonal variant
provides the preconditioner. A non-symmetric (block) Davidson procedure\cite{Davidson.1975} gives the target roots
$x^{r}_{\mu b}$, and the new states of fragment 1 are the dominant eigenvectors, per charge and spin sector, of the
state-averaged reduced density matrix
\begin{equation}
\label{eq:solver_rdm}
    D^{1}_{\mu\nu} = \sum_r w_r\Big[\sum_b x^r_{\mu b}x^r_{\nu b} + \alpha\sum_{t}\sum_b y^{t}_{\mu b}[x^r]y^{t}_{\nu b}[x^r]\Big] ,
\end{equation}
with $\sum_r w_r = 1$. The second term is White's perturbative correction,\cite{White.2005} which adds the directions
that couple to states of fragment 2 outside its current set. This fixes the issue of the rank restriction just like it does for single-site DMRG, allowing for sizes of state spaces that are largely independent of the size of the state spaces used to initialize the solver.
The density filtering can then be conducted in the same way as in the old procedure,\cite{Bauer.2025} with the difference that not only charge, but also multiplicity sectors need to be separated.
The roles of the fragments are then exchanged, and the procedure is repeated until the target energies change by less than a
threshold over a sweep. Note that the target roots should comprise complete (near-)degenerate manifolds, since a model space
optimized for part of a degenerate manifold describes the remaining components poorly.

As in Ref.~\onlinecite{Bauer.2025}, the states are optimized at XR[0] and the higher orders are evaluated on top, since states
optimized at a higher order were not found to give better results.

\subsection{\label{sec:selection}Selection of the fragment CI spaces}

Each charge and spin sector of a fragment has its own selected configuration space. The bare fragment selects the
configurations of its internal correlation, but not those through which it responds to its partners. Therefore
independent HCI selections are performed with the same threshold $\varepsilon$ for the bare fragment, for the fragment
in the field of point charges representing the charge-transfer partner (charged sectors), and for the fragment in weak
uniform electric fields $\pm F\opr{r}_\alpha$, $\alpha = x, y, z$, which select the polarization directions behind
induction and dispersion, and take the union of the selected spaces.


\subsection{\label{sec:core}Frozen cores}

The fragment active spaces are embedded in frozen cores, which have to be removed from the XR expansion without
violating its assumption of orthonormal orbitals within each fragment. The core orbitals
$\ket{\chi_c}$ of all fragments are orthonormalized jointly (L\"owdin),
\begin{equation}
    \ket{\chi_c'} = \sum_{d} \ket{\chi_d}\,[\mathbf{s}_{cc}^{-1/2}]_{dc} ,
\end{equation}
where $\mathbf{s}_{cc}$ is the overlap matrix of all core orbitals, and projected out of the active and virtual orbitals $\ket{\chi_v}$,
\begin{equation}
    \ket{\chi_v'} = \ket{\chi_v} - \sum_{cd} \ket{\chi_c}\,[\mathbf{s}_{cc}^{-1}]_{cd}\,s_{dv} .
\end{equation}
The projected active orbitals of a fragment are slightly non-orthonormal, so orthonormality is restored by a L\"owdin step on
the active orbitals of each fragment alone. The active space is then projected out of the virtual space of the corresponding fragment and the virtual orbitals are orthonormalized afterwards. A joint L\"owdin step over
all non-core orbitals would rotate virtual character into the active space and create an orbital-space offset against
any reference, which looks like an XR error. The active orbitals of different fragments still overlap, but all of them are orthogonal to the orthonormal cores. In the space of determinants with all cores doubly occupied,
the Hamiltonian is then exactly
\begin{align}
\label{eq:core_fold}
    \opr{H} ={}& E_\mathrm{core} + \sum_{pq\in\mathrm{act}}\Big(t + \sum_m \big[u^{(m)} + g^{(m)}\big]\Big)_{pq}\opr{E}_{pq} \nonumber\\
    &+ \tfrac12\sum_{pqrs\in\mathrm{act}}(pq|rs)\big(\opr{E}_{pq}\opr{E}_{rs} - \delta_{qr}\opr{E}_{ps}\big) ,
\end{align}
whatever the mutual overlap of the active orbitals. Here $t$ is the kinetic energy, $u^{(m)}$ the attraction by the
nuclei of fragment $m$, $g^{(m)}_{pq} = \sum_{c\in m}[2(pq|cc) - (pc|cq)]$ the Coulomb and exchange potential of its
(orthonormalized) core and $E_\mathrm{core}$ the closed-shell core energy. The core potential of fragment $m$ is added to
the nuclear attraction of fragment $m$, which keeps the fragment-additive form of the one-electron operator required by
the diagrams, and $E_\mathrm{core}$ is partitioned into fragment and pair terms like the nuclear repulsion. Integrals,
densities and contractions therefore run over the active orbitals only.

\section{\label{sec:implementation}Implementation}

The method is implemented in an in-house code, with the fragment CI, the
spin-adapted densities and the contraction kernels of Eq.~\eqref{eq:precontraction} in \textsc{hummr}.\cite{Ugandi.2023b}
The integrals over the absolutely localized fragment orbitals are computed with \textsc{hummr}'s integral backend \textsc{lible}, either
exactly or with the resolution of the identity (RI) approximation.\cite{Weigend.2008}
Intermediates of the precontractions and the CI engine are cached up to a user-defined memory budget, and
densities with up to three operators are stored explicitly.
For identical fragments, the orbitals and selected CI spaces are reused, and for slightly distorted fragments, the selections are seeded with the CI spaces of the similar fragment.

For medium to large fragment spaces, the memory and runtime are set by the CI engine for XR[$\geq2$] and the embedded Davidson problem for XR[$\leq 1$] rather than by the XR
terms. Three measures keep both within the resources of a single node.
First, every large intermediate is either cached or chunked and immediately released if possible. The precontractions and the densities of the CI
engine are kept in caches whose total size is bounded by a user-defined memory budget, the densities of a fragment
whose states did not change are reused in the next sweep of the state optimization, and the contraction kernels of
\textsc{hummr} process the states of one side in batches of bounded size, so that the intermediates with four to six
free orbital indices are never formed in full.
Second, the CI solves of the large sectors run in separate worker processes, whose results are stored on disk and whose memory is returned to the operating system when they finish. In the
Davidson procedure the guess and result vectors, which span the full CSF space of the active fragment, are released as
soon as they have entered the subspace.
Third, in addition to the multithreading inside \textsc{hummr}, the dimer matrices are evaluated in several processes
that share the fragment densities and integrals in memory. Each transition of the first fragment is assigned to one
process for all XR orders and diagram classes, so that its precontractions are built once and reused as in a serial
run, and only the small partial matrices are summed at the end.

In total, the code combines the OpenMP parallelism of BLAS and of \textsc{hummr} with Python-side worker processes at two stages of the computation, first for the CI selections together with the CASCI solves that initialize the state spaces, and then for the dimer matrices.
For $N$ fragments, only the blocks of the supersystem matrix between fragment-state products that can couple, i.e.\ are not spin and/or charge forbidden, are
built, and the supersystem eigenvalue problem is solved by a block Davidson procedure.

\section{\label{sec:results}Results and Discussion}

\subsection{\label{sec:comp_details}Computational details}

All applications follow one procedure. The fragments, their charge sectors ($q_0$, $q_0\pm1$ and, for the metal
complexes, $q_0\pm2$, each with all multiplicities allowed by the active space) and the fragment orbitals are set up
first. Before any energy is computed, an overlap screen evaluates the truncated overlap matrices $\mathbf{S}^{[n]}$,
$n = 1, 2, 3$, of the optimized model product space. Its lowest eigenvalue $\lambda_\mathrm{min}$ and its convergence
with $n$ decide whether the plain overlap series applies. This is the case for all systems of this work
($\lambda_\mathrm{min}(\mathbf{S}^{[2]}) \gtrsim 0.3$, converged at $n = 2$--3), while systems with a single strongly overlapping orbital pair
are treated in the companion paper.\cite{PaperB} The reference is always the CASCI (``FCI'') or DMRG energy of the union of
the fragment active spaces in the same fragment orbitals, so that the reported deviations measure the XR
approximation alone and not the choice of orbitals.

The fragment orbitals are obtained from an SCF of the isolated fragment in \textsc{hummr} using RHF or
ROHF,
followed by the selection of
the active orbitals by their atomic-orbital weights (e.g.\ Cu 3d, or the $p_z$ orbitals for $\pi$
spaces), or from a CASSCF of the monomer for the acenes. Open-shell fragments often have several ROHF solutions,
and the solution reached depends on the guess, e.g.\ for Cu(hfac)$_2$ at the 298\,K geometry, the core guess converges to a
ligand-hole state instead of the energetically lower Cu$^{2+}$ d$^9$ state, which is reached from the orbitals of the 30\,K
structure. The workflow therefore checks the character of the singly occupied orbitals (e.g.\ their Cu 3d weight), not
only the convergence.
In all applications, the integrals are computed with the RI-JK approximation in the def2-universal-JKFIT auxiliary
basis\cite{Weigend.2008} for the SCF, the CASCI and XR alike, so that all steps use the same integrals.

The workflow takes the atoms of every fragment, their charge and
spin sectors as well as the target charge and spin sectors and a set of systematically improvable thresholds as input.
The default thresholds are a density filter of $10^{-8}$ with at most 20 states per sector for the acenes and $10^{-10}$ with 60--100 states per sector otherwise, initializing the state spaces with the 8 energetically lowest states per sector, White's weight
$\alpha = 10^{-3}$, convergence of the target energies to $10^{-6}\,E_\mathrm{h}$ between sweeps and of the Davidson
residuals to $10^{-4}$ and
fields of $F = 10^{-3}$\,a.u. for the CI selection, and otherwise the default parameters of \textsc{hummr}.
These defaults are rather tight and can be loosened for faster and
less memory-intensive computations if \muEh\ accuracy is not required.
All SCF, CASSCF, CASCI and selected CI (HCI) calculations, including the fragment CI of XR, are performed with
\textsc{hummr},\cite{Ugandi.2023b} the LASCI and LASSIS calculations with the \textsc{mrh} extension of
\textsc{PySCF},\cite{Sun.2020} and the DMRG calculations with the spin-adapted (SU(2)) DMRG\cite{Sharma.2012} of
\textsc{block2}.\cite{Zhai.2023} All computations were run on a single node with at most 64 threads and 128\,GB of RAM (AMD EPYC Milan, Zen~3).

\subsection{\label{sec:res_acenes}$\pi$-stacked acenes}

Acene aggregates are common weakly overlapping correlated fragments and have been used in the literature to test
fragment-based multireference methods,\cite{Abraham.2020, Braunscheidel.2023} with direct relevance for singlet
fission.\cite{Smith.2010, Casanova.2018} Every molecule is a fragment with its $\pi$ active space and the overlap of the $\pi$
spaces is small ($\lambda_\mathrm{min}(\mathbf{S}^{[2]}) = $ 0.82--0.84 for cofacial dimers at 3.5\,\AA), so that
the acenes test the fragment CI spaces, the state optimization and the scaling with the number of fragments rather
than the overlap series. This also enables comparison to other state-of-the-art methods, which are not built to handle systems with intermediate to strong overlap.
For a fair comparison all acene computations were conducted using 16 threads and no worker parallelism, unless explicitly specified.

\begin{figure*}
    \includegraphics[width=\textwidth]{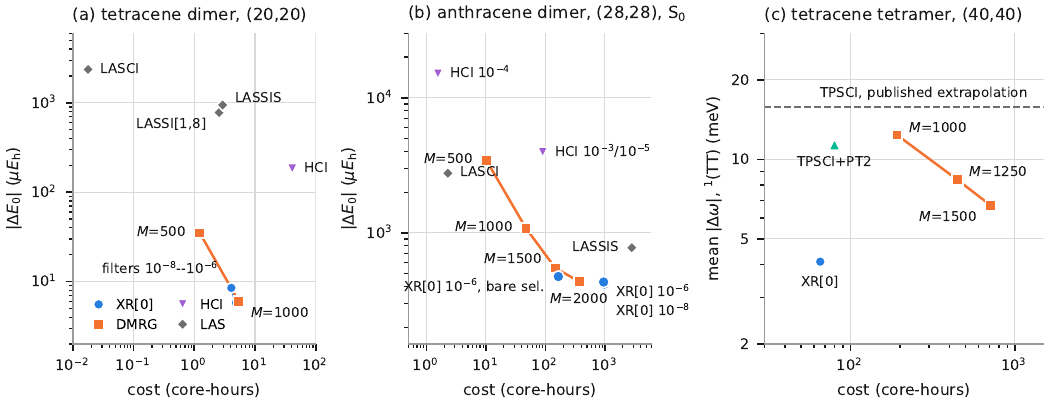}
\caption{\label{fig:cost}Computational effort against accuracy with respect to the extrapolated DMRG reference.
    (a) Tetracene dimer, (10,10) per molecule, four state-averaged singlets: error of the ground-state energy.
    (b) Anthracene dimer, (14,14) per molecule, ground state only: error of the ground-state energy, XR[0] with the
    density filters $10^{-8}$ and $10^{-6}$, and with the selection for the bare fragments only (bare sel.,
    Sec.~\ref{sec:res_anthracene}).
    (c) Tetracene tetramer in the Hamiltonian of Ref.~\onlinecite{Braunscheidel.2023}: mean absolute error of the six
    ${}^1$(TT) excitation energies (Fig.~\ref{fig:tt_levels}).}
\end{figure*}

\subsubsection{Order convergence and comparison with supersystem methods}
For the eclipsed benzene dimer at 3.5\,\AA\ (cc-pVDZ, (6,6) per monomer), XR[0], XR[1] and XR[2] deviate from FCI by
$-1.4$, $+1.3$ and $+1.8\muEh$, and with state-averaged fragment states all excited roots are within
0.6\muEh. For the naphthalene dimer the orders differ by at most 1.4\muEh, so that XR[0] is converged in
the overlap series for $\pi$ stacks, and the acene clusters below are evaluated at XR[0]. Table~\ref{tab:acene_dimers}
compares XR[0] with a supersystem HCI, LASCI/LASSIS\cite{Hermes.2019, Agarawal.2024} and DMRG in the same orbitals,
against extrapolated DMRG or FCI in the case of benzene. The fragment spaces of XR are selected with the generator threshold
$10^{-3}$ and $\varepsilon = 10^{-5}$, which are complete for benzene, while complete (10,10) spaces bring the naphthalene
dimer from $+7.6$ to $+2.1\muEh$. The supersystem HCI, which has to select in the product of the
fragment spaces, degrades along the series, with $\varepsilon = 10^{-4}$ from 0.18 to 5.8 and
15\mEh, and even with the thresholds of the XR fragment spaces it is 80 and 9.5 times further
from the reference than XR[0] for the naphthalene and anthracene dimers. For naphthalene, HCI also took 1.4 times the wall time (17:41 against 12:40\,min) and 2.2 times the memory. LASSIS, which couples one state per
charge and spin sector, is 0.56 and 1.06\mEh\ above the reference for the benzene and naphthalene
dimers, i.e.\ 400 and 140 times further from it than XR[0], at a similar wall time for naphthalene of 11:55\,min. For anthracene, LASSIS is 775\muEh\ above the reference, 1.9 times further from it than XR[0], and took 44\,h on 64 threads (2830 core hours) against 22\,h (970 core hours) for the XR[0] ground state (Fig.~\ref{fig:cost}b). For dimers of this size DMRG is
the most economical method (naphthalene: $+5.8\muEh$ at $M = 500$ after 58\,s), and XR[0] matches
DMRG with $M = 2000$ for anthracene with errors of $+416$ against $+434\muEh$, respectively, at 2.6 times the core hours, or at less than half of them with a smaller selection (Fig.~\ref{fig:cost}b).
It should be noted here that the matrix product states of DMRG are a much better representation of the delocalized $\pi$ system than configurations, which are better suited for systems where not every orbital is strongly coupled to every other orbital, as e.g.\ in metal complexes.
Hence, for acenes DMRG has a clear advantage over HCI and therefore also over XR with HCI fragment solvers.

\begin{table}
    \caption{\label{tab:acene_dimers}Acene dimers, full $\pi$ spaces, ground state error in $\mu E_\mathrm{h}$ against the
    extrapolated DMRG (benzene: FCI), all in the same frozen orbitals. Benzene and naphthalene have eclipsed geometries at 3.5\,\AA,
    cc-pVDZ and for anthracene the crystal pair\cite{Brock.1990} was used at 6-31G$^*$.
    }
    \begin{ruledtabular}
    \begin{tabular}{lrrr}
        & benzene & naphthalene & anthracene \\
        & (12,12) & (20,20) & (28,28) \\
        \hline
        XR[0], $10^{-3}$/$10^{-5}$                                  & $-1.4$   & $+7.6$  & $+416$ \\
        HCI, $10^{-4}$                         & $+185$   & $+5780$ & $+15\,010$ \\
        HCI, $10^{-3}$/$10^{-5}$               & $+6.9$   & $+615$  & $+3944$ \\
        LASCI\footnotemark[1]                  & $+1069$  & $+1975$ & $+2760$ \\
        LASSIS\footnotemark[1]                 & $+563$   & $+1058$ & $+775$ \\
        DMRG, $M = 2000$                                   & --                & $+0.03$ & $+434$ \\
    \end{tabular}
    \end{ruledtabular}
    \footnotetext[1]{LASCI and LASSIS solve every fragment by FCI, so that their errors contain only the missing
    inter-fragment correlation. Since the anthracene crystal pair interacts much more weakly than the eclipsed stacks at
    3.5\,\AA, LASSIS is more accurate for the (28,28) than for the (20,20) dimer, although the active space is larger.}
\end{table}

\subsubsection{Fragment spaces and state truncation}
The computational effort and error of XR are mainly controlled by two thresholds, the selection threshold $\varepsilon$ of the fragment CI spaces and
the filter of the fragment density matrix, Eq.~\eqref{eq:solver_rdm}, both of which can be converged individually. For a
herringbone naphthalene dimer of the crystal\cite{Hoser.2017} (6-31G$^*$, (10,10) per molecule), XR with complete fragment spaces agrees with DMRG, $M = 2000$,
to $<1\muEh$ in 22\,min, and the ground state
approaches it as $+4.2$, $+0.15$ and $+0.10\mEh$ for $\varepsilon = 10^{-3}$, $10^{-4}$ and
$3\cdot10^{-5}$, with the number of fragment states converged at 20 per sector.
The density filter convergence is shown in Table~\ref{tab:tetracene} for the herringbone tetracene dimer of the TPSCI study\cite{Braunscheidel.2023} (6-31G$^*$, (10,10)
per molecule, four singlet roots) against an extrapolated DMRG reference. The filter $10^{-7}$ gives the
same energies as $10^{-8}$ at 88 instead of 95 states per fragment, and $10^{-6}$ is the loosest filter without a real loss.
Looser filters need more sweeps, so the run becomes both slower and less accurate (footnote of
Table~\ref{tab:tetracene}). At matched accuracy XR is faster than DMRG with $M = 1000$ (Fig.~\ref{fig:cost}a), by 10\,\% at $10^{-7}$
with the same ground-state error and smaller errors for two of the three excitation energies, and by 25\,\% at
$10^{-6}$ with comparable errors. LASCI and LASSIS in the same orbitals are 2.4 and 0.95\mEh\ above the reference, i.e.\ 100 to
400 times further from it than XR, and LASSIS takes 11\,min. Its excitation energies are 0.16, 0.74 and 1.69\,eV too
high, since its model space contains no local excitations, so that its second and third roots are charge-hop and
spin-flip states instead of the excitons. The supersystem HCI with the thresholds of the XR fragment spaces is
183\muEh\ and 5.7--7.1\,meV off, i.e.\ 21 and 5--10 times further from the reference than XR at $10^{-6}$, at 10
times the wall time and 7 times the memory (45\,GB).

\begin{table}
    \caption{\label{tab:tetracene}Herringbone tetracene dimer, 6-31G$^*$, (10,10) per molecule, 16 threads: wall time, states per fragment, and errors of $E_0$ and of the three excitation energies against the extrapolated DMRG.}
    \begin{ruledtabular}
    \begin{tabular}{lcccl}
        method & wall (min:s) & $n_{\mathrm{states}}$ & $\Delta E_0$ ($\mu E_\mathrm{h}$) & $\Delta\omega$ (meV) \\
        \hline
        XR, $10^{-8}$ & 20:56 & 95 & 5.8 & 1.10/0.40/0.36 \\
        XR, $10^{-7}$ & 18:15 & 88 & 5.8 & 1.12/0.47/0.38 \\
        XR, $10^{-6}$ & 15:16 & 69 & 8.5 & 1.39/0.84/0.59 \\
        XR, $10^{-5}$\footnotemark[1] & 19:11 & 35 & 121 & 2.70/2.22/1.76 \\
        DMRG, $500$  & 4:37  &  & 35  & 1.97/1.97/1.11 \\
        DMRG, $1000$ & 20:16 &  & 6.0 & 0.70/0.90/0.69 \\
        LASCI          & 0:04 &  & 2370 & -- \\
        HCI
        & 153:47 &  & 183 & 6.73/7.06/5.72 \\
        LASSIS         & 10:57 &  & 947 & 162/743/1686\footnotemark[2] \\
    \end{tabular}
    \end{ruledtabular}
    \footnotetext[1]{Slower than $10^{-6}$ although every fragment step is cheaper (72 instead of
    105\,s) because the solver converges more
    slowly and needs 14 instead of 8 Davidson solves, i.e.\ 7 instead of 4 sweeps.}
    \footnotetext[2]{No local excitations in the LASSIS model space, so roots 2 and 3 are charge-hop and spin-flip states.}
\end{table}

\subsubsection{\label{sec:res_anthracene}The anthracene dimer as a large-fragment case}
With (14,14) per molecule, the full $\pi$ space of an anthracene pair of the crystal\cite{Brock.1990} (6-31G$^*$, (28,28) for the dimer)
tests XR where the fragment spaces themselves are large. The complete monomer space (2.76\,M CSFs for the
singlet) is solved exactly and serves to choose the selection. With a generator threshold of $10^{-3}$ and
$\varepsilon = 10^{-5}$, the selected spaces hold 30\,\% of the configurations, and the monomer errors are
40\muEh\ for S$_0$ and at most 3\,meV for the excitation energies. The dimer, with four state-averaged
singlets, is compared with a DMRG ladder up to $M = 2000$ in Table~\ref{tab:anthracene}. XR[0] lies 17\muEh\ below
DMRG at $M = 2000$ and 0.42\mEh\ above its extrapolation, of which about 0.08\mEh\ is the selection error
of the two monomers. The exciton pair of the monomer S$_1$ (3.924\,eV) is reproduced within 2--3\,meV
of $M = 2000$ and 5--9\,meV of the extrapolation. The third excited singlet, near twice the monomer triplet
energy and probably ${}^1$(TT), was found by DMRG only at $M = 2000$, so that its extrapolation is not meaningful. XR
places this state 13\,meV below the $M = 2000$ value. LASCI in the same orbitals is 2.3\mEh\ above XR, and
LASSIS, computed for the ground state only, is 0.36\mEh\ above XR (Table~\ref{tab:acene_dimers}).

\begin{table}
    \caption{\label{tab:anthracene}Anthracene dimer (crystal pair), 6-31G$^*$, (14,14) per molecule, four state-averaged
    singlets: ground-state energy relative to the extrapolated DMRG and excitation energies.}
    \begin{ruledtabular}
    \begin{tabular}{lrrrr}
        method & $\Delta E_0$ (m$E_\mathrm{h}$) & \multicolumn{3}{c}{$\omega$ (eV)} \\
        \hline
        DMRG, $M = 1000$ & $+1.08$ & 3.936 & 3.946 & 5.083 \\
        DMRG, $M = 1500$ & $+0.55$ & 3.928 & 3.931 & 5.080 \\
        DMRG, $M = 2000$ & $+0.43$ & 3.926 & 3.928 & 4.937 \\
        DMRG, extrap.    & 0                & 3.919 & 3.917 & -- \\
        XR[0]            & $+0.42$ & 3.924 & 3.926 & 4.924 \\
    \end{tabular}
    \end{ruledtabular}
\end{table}

This case is the most expensive XR run of this work, and its cost is dominated by the CI selection and the initial solves rather than by the XR terms. The selection takes 11.5\,h on 64 threads and most of that comes from field
directions that add almost no configurations. The initial sector solves took 4.1\,h on 32 threads and the four sweeps of the
state-averaged optimization 47.7\,h,
on 16 threads, against 5.8\,h on 64 threads for the DMRG
ladder of four roots up to $M = 2000$, i.e.\ about 4.4 times the core hours of DMRG (1630 against 372) for the same accuracy. For the
ground state alone (Fig.~\ref{fig:cost}b), the sweeps take 6.4\,h, and XR[0] needs 2.6 times the core hours of the DMRG
ladder (970 against 372) at the same error. The supersystem HCI with the thresholds of the XR fragment spaces is 9.5
times further from the reference at a tenth of the cost, and LASSIS is 1.9 times further at 2.9 times the cost. These
runs used the tightest density filter, $10^{-8}$. For the tetracene dimer (Table~\ref{tab:tetracene}), $10^{-6}$ is
about as accurate, with a ground-state error of 8.5 instead of 5.8\muEh\ and excitation energies within 0.5\,meV of the
$10^{-8}$ values, while it keeps 27\,\% fewer fragment states. For the anthracene ground state, $10^{-6}$ changes the
error by only 15\muEh\ ($+432\muEh$), and together with a larger cache of the operator lists of the $\sigma$ vectors
the sweeps take 5.2 instead of 6.4\,h (Fig.~\ref{fig:cost}b). The selection and the initial CASCI solves, which do not depend on the filter or even XR in general, still dominate the cost. Restricting the selection to the bare fragments, i.e.\ 14 instead of 124 HCI runs without fields
and point charges, shortens the selection from 11.5\,h on 64 threads to 2.3\,h on 16 threads, and with at most 16 threads in every step the complete ground-state calculation takes 10.3\,h or 165 core
hours, less than half of the DMRG ladder. The smaller fragment spaces raise the error by 42\muEh\ to $+474\muEh$,
still roughly on par with DMRG accuracy at $M=2000$ at the cost of a DMRG run with $M = 1500$.

\subsubsection{Three-body terms}
The dimer-truncated XR used for $N > 2$ (Sec.~\ref{sec:spin})
lacks the three-body terms.
Table~\ref{tab:threebody} quantifies them
for benzene trimers with complete $\pi(4,4)$ spaces against FCI of the trimer. In the eclipsed stack at 3.5\,\AA, the
XR error is almost exactly the negative of the FCI three-body energy $E_3$, and it does not cancel in the singlet--triplet
gap ($+163\muEh$). In the herringbone packing of the crystal,\cite{Abraham.2020} $|E_3|$ is three to twenty times
smaller and the gap errors are 6 and 1\muEh. In the open trimer the pairwise XR itself is non-additive by
$+42\muEh$, i.e.\ the three-body terms of the overlap expansion exceed the physical $E_3$ there. In all cases
the missing terms are 0.6--2\,\% of the pair interactions. For a naphthalene tetramer with (4,4) per molecule, the
error is a nearly uniform shift of $+311$ to $+319\muEh$, and the excitation energies are within
8.5\muEh\ of FCI. The three-body terms therefore set the accuracy of total energies of compact clusters, but
largely cancel in the energy differences of interest.

\begin{table}
    \caption{\label{tab:threebody}
    XR $-$ FCI in
    $\mu E_\mathrm{h}$ for the benzene trimer with $\pi(4,4)$ per ring, cc-pVDZ and complete fragment spaces.
    The FCI three-body energy $E_3$ and the non-additive part of the
    pairwise XR (n.a.) are shown as well for the stack and herringbone (HB) geometry.}
    \begin{ruledtabular}
    \begin{tabular}{lrrrrr}
        trimer & S & T & gap & $E_3$ & n.a. \\
        \hline
        stack 3.5\,\AA      & $-278.5$ & $-115.3$ & $+163.2$ & $+287.2$ & $+8.7$  \\
        stack 4.0\,\AA      & $-38.2$  & $-8.3$   & $+29.9$  & $+42.2$  & $+4.0$  \\
        HB compact & $+105.5$ & $+99.3$  & $-6.2$   & $-103.5$ & $+1.9$  \\
        HB open    & $+27.7$  & $+28.6$  & $+0.9$   & $+14.2$  & $+41.8$ \\
    \end{tabular}
    \end{ruledtabular}
\end{table}

\subsubsection{\label{sec:res_tetramer}The herringbone tetracene tetramer}
The tetracene tetramer of the TPSCI study\cite{Braunscheidel.2023} (6-31G$^*$, (10,10) per molecule, i.e.\ (40,40)) has
six inequivalent pairs. Every pair is optimized separately with state-averaged fragment states, the states are merged per
fragment, and the lowest $^1$(TT) states of the tetramer are obtained from the pair Hamiltonians as in
Eq.~\eqref{eq:nfrag}. For a direct comparison with TPSCI, the calculation uses the Hamiltonian of the TPSCI study, i.e.\
its geometry and its cluster mean-field (CMF) orbitals. Since these are orthonormal supersystem orbitals with tails of
0.3--1.4\,\% on the neighbors, XR uses their best absolutely localized approximation per molecule, obtained from an SVD against the absolutely localized orbital space, with the active orbitals of each molecule
rotated among themselves into the monomer natural orbitals.
The active orbitals have a minimum projection weight of 0.992 onto the CMF active space,
so XR solves a slightly different CASCI, and only the excitation energies are compared. The reference is a
state-averaged DMRG in exactly the integrals of the TPSCI study, extrapolated from $M = 1000$, 1250 and 1500
(Table~\ref{tab:tetramer}).

\begin{table}
    \caption{\label{tab:tetramer}Excitation energies of the six ${}^1$(TT) states of the tetracene tetramer of Ref.~\onlinecite{Braunscheidel.2023}, (40,40), from DMRG extrapolated in $M$ (eV), and the deviations of the
    published TPSCI extrapolation,\cite{Braunscheidel.2023} of TPSCI ($M = 50$ cluster states, CIPSI $10^{-3}$, +PT2) rerun in the same integrals,
    and of XR[0] (meV).}
    \begin{ruledtabular}
    \begin{tabular}{lrrrr}
        state & DMRG & TPSCI, publ. & TPSCI & XR[0] \\
        \hline
        ${}^1$(TT) & 3.6043 & $+19.5$ & $+15.4$ & $+5.4$ \\
        ${}^1$(TT) & 3.6185 & $+16.0$ & $+11.1$ & $+2.5$ \\
        ${}^1$(TT) & 3.6253 & $+17.3$ & $+14.9$ & $+10.6$ \\
        ${}^1$(TT) & 3.6382 & $+17.0$ & $+11.3$ & $+0.9$ \\
        ${}^1$(TT) & 3.6744 & $+11.1$ & $+7.8$  & $+0.8$ \\
        ${}^1$(TT) & 3.6846 & $+13.9$ & $+7.8$  & $+4.4$ \\
        \hline
        core hours & 712 & -- & 80 & 65 \\
    \end{tabular}
    \end{ruledtabular}
\end{table}

\begin{figure}
    \includegraphics[width=\columnwidth]{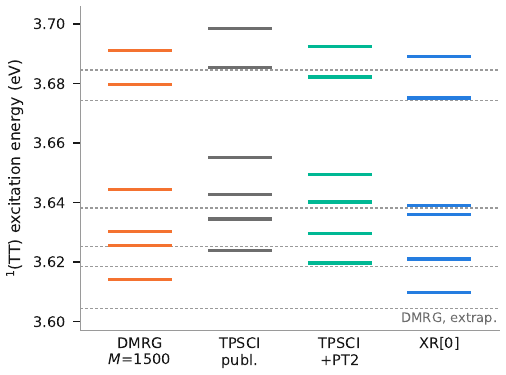}
    \caption{\label{fig:tt_levels}Excitation energies of the six ${}^1$(TT) states of the tetracene tetramer of
    Ref.~\onlinecite{Braunscheidel.2023} in its Hamiltonian for DMRG at $M = 1500$, the published TPSCI extrapolation, TPSCI
    (+PT2) rerun in the same integrals and XR[0], against DMRG extrapolated in $M$ (dotted lines). XR uses fragment-local
    approximations of the orbitals.}
\end{figure}

XR[0] reproduces the six triplet-pair states within 1--11\,meV of DMRG, each closer than in both TPSCI
calculations (Fig.~\ref{fig:tt_levels}). The published TPSCI excitation energies are 11--20\,meV too high, because the PT2 extrapolation
of TPSCI lowers the ground state by 0.55\mEh\ too much, while its excited states agree with DMRG to
0.2\mEh. Each state is extrapolated separately and linearly in the PT2 correction, and the ground state, which has
the largest correction, is the most sensitive to any curvature of the extrapolation. The single TPSCI rerun of this study at a
loose selection threshold misses more correlation in every state, but in a similar way for all of them, since all
states share the cluster basis and the PT2 treatment, so that these errors largely cancel in the excitation energies,
which are therefore closer to DMRG than the extrapolated ones. The DMRG reference itself is extrapolated as well, and the
excitation energies still change by about 10\,meV from $M = 1500$ to the extrapolation, but this extrapolation is
stable, because the gaps decrease smoothly and monotonically from $M = 1000$ over 1250 to 1500 for all states. Moreover, XR[0],
which, like TPSCI, rests on selected CI spaces, agrees better with DMRG (mean deviation 4.1\,meV) than with
TPSCI (7.3\,meV from the rerun, 11.7\,meV from the published values), which indicates
that the deviations stem from TPSCI and not from the DMRG reference.
The six ${}^1$(TT) states can be straightforwardly identified due to the product-space basis of the XR Hamiltonian and have triplet-pair weights of 0.96--0.98.
The XR calculation takes 1.0\,h on 64 cores
(4 pair processes of 16 threads) at a peak of 68\,GB, TPSCI 1.25\,h on 64 cores at 25\,GB, and
the DMRG ladder about 25\,h on 32 cores at up to 112\,GB (Fig.~\ref{fig:cost}c).

\subsection{\label{sec:res_feo2}Oxygen binding to a heme model}

\begin{figure}
    \includegraphics[width=\columnwidth]{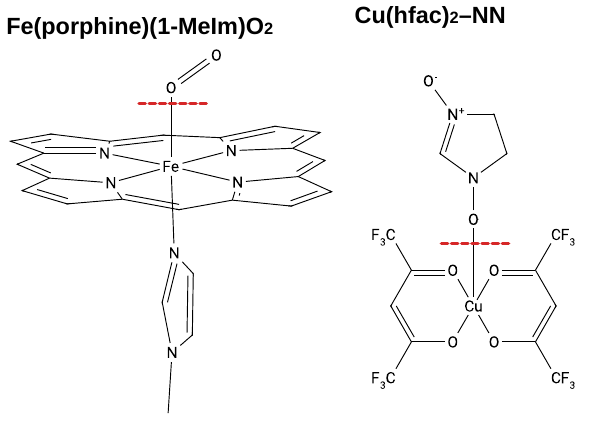}
    \caption{\label{fig:structures}The two transition-metal examples with their fragment cuts (red). Left: the heme
    model Fe(porphine)(1-MeIm)O$_2$, cut at the Fe--O bond.
    Right: the Cu(hfac)$_2$--nitronyl nitroxide (NN)
    unit of the breathing crystal, cut at the Cu--O(NO) bond.
    The 30 and 298\,K structures have the same bonding and differ in the Cu--O distance.}
\end{figure}

The nature of the Fe--O$_2$ bond in oxyheme, Pauling's low-spin Fe(II) with singlet O$_2$\cite{Pauling.1964} against
Weiss's Fe(III) with superoxide,\cite{Weiss.1964} is a classic multireference problem.\cite{Jensen.2005, Chen.2008}
The model Fe(porphine)(1-methylimidazole)O$_2$, derived from the crystal structure of the picket-fence complex [Fe(TpivPP)(1-EtIm)(O$_2$)],\cite{Li.2013} is split into the fragments
Fe(porphine)(1-MeIm) and O$_2$ (Fig.~\ref{fig:structures}).

 The orbitals are taken from a state-averaged CASSCF(14,12) of the complex (two
singlets, two triplets and a quintet, cc-pVDZ, RI), which relaxes to four Fe 3d and eight O$_2$ orbitals. Its ground
state is the singlet, with two singlet-coupled Fe--O pairs, $\sigma$ (d$_{z^2}$--$\pi^*_\sigma$) and $\pi$
(d$_\pi$--$\pi^*_\pi$), and strong multiconfigurational character, with a maximum CSF weight of 0.34. The SC-NEVPT2 triplet lies
0.42\,eV higher, within the range of the CASPT2 study of Jensen, Roos and Ryde.\cite{Jensen.2005} The active
orbitals are then made strictly fragment-local. Each fragment orbital is expanded in the atomic orbitals of its own
fragment only, which gives four Fe orbitals with six electrons and eight O$_2$ orbitals with eight electrons.
The resulting CASCI energy in the local orbitals is 29.1\mEh\ above the relaxed
one, but the singlet--triplet gap is affected much less with 9.8 against 12.4\mEh.

\begin{figure}
    \includegraphics[width=\columnwidth]{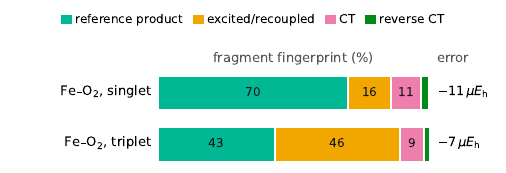}
    \caption{\label{fig:fingerprints}Fragment fingerprints of Fe(porphine)(1-MeIm)O$_2$: weights of the fragment-state
    products in the XR[2] singlet and triplet, grouped into the reference product (Fe(porphine)(1-MeIm) and O$_2$, both
    neutral and in their ground states, i.e.\ Fe($S=1$)$\times$O$_2$($S=1$)), excited or spin-recoupled neutral
    fragments, charge transfer Fe $\to$ O$_2$ (Fe(III)$\times$O$_2^-$) and reverse charge transfer, with the XR[2]
    error of each state against CASCI in the same local orbitals.}
\end{figure}

Despite two covalent Fe--O pairs, the overlap screen gives $\lambda_\mathrm{min}(\mathbf{S}^{[n]}) = $
0.47 / 0.57 / 0.57 ($n = 1, 2, 3$) for the singlet, converged at second order. XR[0], XR[1] and XR[2] deviate
from the CASCI in the local orbitals by $+1.1$, $-7.8$ and $-10.6\muEh$ (singlet), $+2.2$, $-5.3$ and
$-7.2\muEh$ (triplet) as well as $+2.9$, $-0.3$ and $+0.5\muEh$ (quintet), while running for 7--13\,min at 16 threads and at most
31\,GB. The product basis yields the bonding picture directly as the weights of the fragment-state products in
the XR[2] eigenvectors. The singlet consists of 70\,\% Fe($S=1$)$\times$O$_2$($S=1$) (Fig.~\ref{fig:fingerprints}), 16\,\%
Fe($S=0$)$\times$O$_2$($S=0$), 11\,\% Fe(III)$\times$O$_2^-$, and 3\,\% reverse charge
transfer.
XR thus describes the bond as two covalent Fe--O pairs with 14\,\% ionic, Weiss-type, contributions.
This is a different partition of the same multiconfigurational wave function, in which delocalized orbitals show a Pauling-type bonding pair with a large antibonding admixture.\cite{Jensen.2005}
The ratio of the triplet--triplet to the singlet--singlet products in the neutral part, 70:16 or 4.4:1, might suggest a strong triplet character, but for two perfectly paired, singlet-coupled Fe--O pairs, the recoupling to fragment spins already gives 3:1, simply due to the multiplicities.
Hence, the neutral part has some additional local triplet character toward the Fe($S=1$)/$^3$O$_2$ coupling of the ozone model\cite{Goddard.1975} compared to the simple ideal two-bond model.
The model is in the gas phase, and it has been found that the protein, due to its polar environment and a hydrogen bond to O$_2$,
strengthens the Weiss-type character relative to the gas-phase complex.\cite{Chen.2008}

\subsection{\label{sec:res_cu}Exchange coupling in a copper(II)--nitroxide breathing crystal}

The Cu(hfac)$_2$L breathing crystals\cite{Romanenko.2011, Veber.2008} contain the three-spin unit ON--Cu--NO, whose
nitroxide coordinates equatorially at low temperature and axially at room temperature, with a switch of the magnetic
coupling. The toluene solvate with L = 2-(1-butyl-1$H$-pyrazol-4-yl)-4,4,5,5-tetramethyl-4,5-dihydro-1$H$-imidazole-3-oxide-1-oxyl
provides both coordination modes of the same compound, at 30\,K (Cu--O(NO) 2.089\,\AA, equatorial) and at 298\,K
(2.343\,\AA, axial).\cite{Romanenko.2011} One Cu--NO pair is cut from each structure (Fig.~\ref{fig:structures}), with the nitroxide truncated to the
2-H-imidazoline nitronyl nitroxide (NN). The Cu(hfac)$_2$ fragment has an active space of (17, 11), which consists of the eight doubly
occupied orbitals of largest Cu 3s/3p/3d weight, the SOMO, the virtual orbital of largest Cu 4s weight and the Cu 4p$_\sigma$
orbital that points at the nitroxide O, with all hfac electrons in the frozen core and NN has a (13, 9) active space built from the
two in-plane lone pairs of the coordinating O, the N--O $\sigma$ and $\sigma^*$ orbitals, three doubly occupied $\pi$, the
singly occupied $\pi^*$ and one empty $\pi$ orbital. The dimer active space is, with (30, 20) and
53 and 99 million CSFs for the singlet and the triplet, respectively, beyond FCI on the machine used, and the
reference is a DMRG calculation ($M = 1000$, discarded weight $\sim10^{-11}$) with the same orbitals and integrals.
The quantity of interest, $J = (E_S - E_T)/2$ for
$\opr{H} = -2J\,\hat{\mathbf{S}}_\mathrm{Cu}\cdot\hat{\mathbf{S}}_\mathrm{NN}$, is a difference of
$-105$ and $+129\muEh$ between two correlated energies.

The Cu 4p$_\sigma$ orbital overlaps strongly with the lone pairs of the coordinating O.
$\lambda_\mathrm{min}(\mathbf{S}^{[n]})$ is $-0.01$ / 0.32 / 0.34 (equatorial) and 0.09 / 0.33 / 0.34
(axial) for $n = 1, 2, 3$, against 0.32 / 0.44 / 0.44 and 0.45 / 0.53 / 0.53 without the 4p$_\sigma$
and the N--O $\sigma$ pair. The first-order overlap is thus (almost) indefinite, but the series converges at second
to third order, so that XR[2] is expected to be accurate and the lower orders are not.

\begin{table}
    \caption{\label{tab:cu}XR $-$ DMRG in $\mu E_\mathrm{h}$ and
    $J$ in cm$^{-1}$ for Cu(hfac)$_2$--NN (30, 20), cc-pVDZ, density filter $10^{-10}$, at most 60 states per sector.}
    \begin{ruledtabular}
    \begin{tabular}{lrrrrrr}
        & \multicolumn{3}{c}{equatorial} & \multicolumn{3}{c}{axial} \\
        & S & T & $J$ & S & T & $J$ \\
        \hline
        XR[0] & $-958$  & $-1007$ & $-6.20$  & $-590$ & $-699$ & $+26.04$ \\
        XR[1] & $-1312$ & $-1350$ & $-7.32$  & $-646$ & $-776$ & $+28.46$ \\
        XR[2] & $-6.9$  & $-7.1$  & $-11.52$ & $+2.8$ & $+4.4$ & $+13.95$ \\
        DMRG  &  &  & $-11.55$ &  &  & $+14.13$ \\
    \end{tabular}
    \end{ruledtabular}
\end{table}

Table~\ref{tab:cu} shows the behavior that the overlap screen predicts. XR[0] and XR[1] are 0.6--1.4\mEh\ too
low, and $J$ is off by 5--14\,cm$^{-1}$, where the antiferromagnetic coupling of the equatorial unit has about half its
magnitude, the ferromagnetic one of the axial unit twice its value, and XR[1] is worse than XR[0]. XR[2] is within
7\muEh\ of DMRG in every state and reproduces $J$ to 0.03\,cm$^{-1}$ (equatorial) and 0.18\,cm$^{-1}$
(axial). XR[0]--XR[2] for both spins take 72\,min (equatorial) and 48\,min (axial) at peaks of
72 and 93\,GB at 32 threads. In the smaller active space without the 4p$_\sigma$ and the N--O $\sigma$ pair (28
electrons in 17 orbitals), all orders agree with the reference to 3\muEh\ and give $J = $ $-9.31$ and
$+12.38$\,cm$^{-1}$. The companion paper treats the strongly overlapping Cu--O pair exactly and recovers $J$
already at the lowest order.\cite{PaperB}

The computed sign switch, antiferromagnetic in the equatorial and ferromagnetic in the axial geometry, is the
behavior of the breathing crystals.\cite{Veber.2008, Fedin.2007} The axial $+14$\,cm$^{-1}$ lies in the range
computed for the weakly coupled high-temperature phase of this family ($+10$ to $+35$\,cm$^{-1}$ in the same
convention\cite{Morozov.2015, SanchezdeArmas.2018}), whereas the equatorial $-12$\,cm$^{-1}$ is far too small
compared with the tens to hundreds of wavenumbers found for strongly coupled triads.\cite{Fedin.2006, Fedin.2007,
Veber.2008, Okazawa.2010} It should be noted that since XR[2] equals the reference in the active space, this discrepancy is a limitation of the model and not of the method.

\section{\label{sec:conclusion}Conclusions and Outlook}

A spin-adapted formulation of excitonic renormalization has been presented, in which every diagram of the overlap
expansion factorizes into reduced fragment transition densities and a single $6j$ coefficient per tensor rank, so that
only one spin component of each fragment and supersystem state is required. Combined with fragment states from a
CSF-based selected CI, whose transition-density contractions are evaluated directly from the coupling coefficients without
forming the densities, and with a Davidson solver in which one fragment is described by its complete selected CI space,
XR applies to fragments with large active spaces and to clusters of many fragments.

In all applications XR reproduces the CASCI or DMRG reference in the same orbitals to a few $\mu E_\mathrm{h}$, whenever
the fragment CI and state spaces are converged. For acene dimers and clusters, where XR[0] is converged in the overlap series, XR was shown to be
competitive with DMRG for dimers of moderate fragments and, for the tetracene tetramer, gives the triplet-pair
excitation energies within 1--11\,meV of DMRG at a tenth of its cost, while also outperforming TPSCI.
For the oxygen binding to a heme model XR was still accurate through all orders and the product basis straightforwardly yields the bonding
picture as two covalent Fe--O pairs with a minor ionic contribution. For the exchange coupling of a
copper(II)--nitroxide breathing crystal the sign switch between the two coordination modes is reproduced and XR[2] was shown to agree with the reference to
0.2\,cm$^{-1}$, although the first-order overlap is indefinite and XR[0] and XR[1] are off by up to
14\,cm$^{-1}$. The remaining errors are controlled by two individually convergeable thresholds of the fragment
spaces and, for compact clusters of more than two fragments, by the missing three-body terms, which largely cancel in
energy differences. Excited states require fragment states that are state-averaged over the target roots.

Hence, XR was shown to be robust over a wide range of chemical applications with far stronger orbital overlaps than other highly accurate multireference fragmentation schemes can handle, but if even a few orbital pairs overlap strongly, the series converges slowly or not at all.
For such systems an exact treatment is presented in the companion paper.\cite{PaperB}

\begin{acknowledgments}
The author thanks Anthony Dutoi for interesting discussions about XR and the in-house code, and Michael Roemelt and Mihkel Ugandi for their support with \textsc{hummr} and \textsc{lible}. Special thanks go to Patrick Norman for hosting and supporting the author at KTH and to Andreas Dreuw for his continued support.
Funding by the Deutsche Forschungsgemeinschaft (DFG, German Research Foundation) -- project number 551708160 and access to the compute resources used in this research from the KCSC Center for High Performance Computing, KTH Royal Institute of Technology, Sweden, are acknowledged as well.
Generative AI (Claude Opus 5.5, Anthropic) was used for language editing, LaTeX typesetting and parts of the
implementation, whose correctness was verified against full product-space evaluations and
FCI reference data. All scientific content, ideas and interpretations are the author's own.
\end{acknowledgments}

\section*{Author Declarations}
\subsection*{Conflict of Interest}
The author has no conflicts to disclose.

\section*{Data Availability Statement}
The data that support the findings of this study as well as the in-house code are available from the author upon reasonable request.

\appendix

\section{\label{app:adjoints}Adjoints}
The CI engine computes the lowering operator strings, which are those with more annihilators than creators, as well as the self-adjoint ones, containing an equal number of creators and annihilators, only for $S_\mathrm{bra} \le S_\mathrm{ket}$. All other densities follow by Hermitian conjugation. A
density channel is labeled by its operator string, its total rank $K$ and its coupling path $P$, i.e.\ the ranks
$k_i$ of the creation--annihilation blocks $\opr{B}^{(k)} = -\sqrt2\,[\opr{a}^\dagger\otimes\tilde{a}]^{(k)}$ (so that
$\opr{B}^{(0)} = \opr{E}_{pq}$ and $\opr{B}^{(1)}_0 = \opr{T}^{(1)}_{pq,0}$) and the intermediate ranks with which these
blocks and the remaining single annihilators are coupled to $K$. For $caa$, for instance, $P = (k_1)$ with
$k_1 \in \{0, 1\}$, because $ca$ can be zeroth or first rank, and $K = \tfrac12$. The convention chosen for how these ranks are sorted in $P$ is left-nested and $P$ is not only limited by the total rank of the tensor, but also due to the additional restriction discussed in Sec.~\ref{sec:rank_bookkeeping}.
The legs are the spherical operators $\opr{a}^\dagger_{\pm1/2} =
\opr{a}^\dagger_{\alpha/\beta}$ and $\tilde{a}_{+1/2} = \opr{a}_\beta$, $\tilde{a}_{-1/2} = -\opr{a}_\alpha$, whose
adjoints are spherical legs again up to a phase, $(\opr{a}^\dagger_m)^\dagger = (-1)^{\frac12+m}\tilde{a}_{-m}$.

Conjugating a coupled string reverses the order of its legs, replaces every leg by its adjoint and turns $q$ into
$-q$. With the standard phase for adjoint spherical tensors, the raising strings, labeled by the path of their
lowering partner $\opr{T}$, are defined as
\begin{equation}
\label{eq:raising}
    \opr{R}^{(K)}_q(P) = (-1)^{K+q}\big(\opr{T}^{(K)}_{-q}(P)\big)^\dagger .
\end{equation}
A self-adjoint string is mapped onto its own type, but with its blocks in reversed order, so that a left-nested path
becomes a right-nested one and has to be expanded in the left-nested paths,
\begin{equation}
\label{eq:selfadjoint}
    \big(\opr{T}^{(K)}_q(P)\big)^\dagger = (-1)^{K+q}\sum_{P'}c_{PP'}\,\opr{T}^{(K)}_{-q}(P') .
\end{equation}
The coefficients $c_{PP'}$ contain the fermionic sign of restoring the canonical operator order and the recoupling
coefficients of the reversed path. They are independent of $q$ and are generated from the components of the
coupled tensors. For one or two blocks they reduce to a sign and a relabeling of the path, e.g.\ $(k_1, k_2) \to (k_2,
k_1)$ for $ccaa$, and paths are mixed by $6j$ coefficients only for three blocks with $k_1 = k_2 = k_3 = 1$. For the
raising strings, Eq.~\eqref{eq:raising} is of the same form with $c_{PP'} = \delta_{PP'}$.

The matrix element of a conjugated string between the stretched components is the conjugate matrix element of the
original string with bra and ket exchanged. Inserting Eq.~\eqref{eq:cg_convention} on both sides, with $q = S_b - S_a$
for a density with bra $b$ and ket $a$, gives
\begin{multline}
\label{eq:adjoint_density}
    \rho^{\dagger(K)}_{ba}(P) = (-1)^{K+q}\,
    \frac{\braket{S_bS_b;K,-q}{S_aS_a}}{\braket{S_aS_a;Kq}{S_bS_b}} \\
    \times\sum_{P'}c_{PP'}\,\rho^{(K)}_{ab}(P') ,
\end{multline}
where $\rho^{\dagger}$ denotes the density of the conjugated string and the orbital indices of $\rho_{ab}$ are taken in
reversed order. The ratio of CG coefficients converts between the two stretched-state normalizations, since bra and ket
exchange their roles in Eq.~\eqref{eq:cg_convention}. The adjoint densities can therefore be formed as scaled, transposed views of
the computed ones instead of being stored.

\section{\label{app:t1}Coupling coefficients of the rank-1 excitation operator}

The rank-1 excitation operator is defined, like $\opr{E}_{pq}$, without a factor $1/\sqrt2$,
\begin{equation}
    \opr{T}^{(1)}_{pq,0} = \opr{a}^\dagger_{p\alpha}\opr{a}_{q\alpha} - \opr{a}^\dagger_{p\beta}\opr{a}_{q\beta} ,
\end{equation}
so that it differs from $\opr{E}_{pq}$ only by the relative sign of the two spin channels. In the recursive scheme of
Ugandi and Roemelt,\cite{Ugandi.2023} which follows Pauncz,\cite{Pauncz.1979} the orbitals are permuted until $p$ and
$q$ occupy the last two positions $N-1$ and $N$, where $\opr{E}_{pq}$ acts as the transposition $\opr{P}(N-1,N)$ of
the last two spins. For $\opr{T}^{(1)}_{pq,0}$ the transposition is replaced by
\begin{equation}
    \opr{V} = 2\hat{s}_z(N-1)\,\opr{P}(N-1,N) ,
\end{equation}
with
\begin{equation}
    2\hat{s}_z = \begin{pmatrix} 1 & 0 \\ 0 & -1 \end{pmatrix}
\end{equation}
in the basis $\{\alpha, \beta\}$ of the spin of electron $N-1$. The local matrix is evaluated in the four Yamanouchi--Kotani routes through the
last two spin couplings onto the $(N-2)$-electron parent of spin $S$, $(a, b, c, d)$ for $S+1$, $S$, $S$ and $S-1$, as
$M_{\mu\nu} = \sandwich{X_\mu}{\opr{V}}{X_\nu}$ with the branching functions $X_\mu$ of Ref.~\onlinecite{Pauncz.1979}
in the $M = S$ convention. Routes through parents of different spin do not mix, and since
$\opr{T}^{(1)}_{pq,0} \ne (\opr{T}^{(1)}_{pq,0})^\dagger$ for $p \ne q$, the $(b,c)$ block need not be symmetric. Evaluating
the remaining elements gives
\begin{equation}
    \mathbf{M}_T(S) =
    \begin{pmatrix}
        -\frac{S}{S+1} & 0 & 0 & 0 \\[4pt]
        0 & \frac{S}{S+1}\,a & -\frac{S}{S+1}\,b & 0 \\[4pt]
        0 & b & a & 0 \\[4pt]
        0 & 0 & 0 & 1
    \end{pmatrix} ,
\end{equation}
with
\begin{equation}
    a = \frac{1}{2S+1} , \qquad b = \sqrt{1-a^2} = \frac{2\sqrt{S(S+1)}}{2S+1} ,
\end{equation}
to be compared with the matrix of $\opr{E}_{pq}$,\cite{Pauncz.1979, Ugandi.2023}
\begin{equation}
    \mathbf{M}_E =
    \begin{pmatrix}
        1 & 0 & 0 & 0 \\
        0 & -a & b & 0 \\
        0 & b & a & 0 \\
        0 & 0 & 0 & 1
    \end{pmatrix} .
\end{equation}
The entries of the $c$ row and the $d$ branch coincide with those of $\opr{E}_{pq}$, which checks the convention. The
block structure and the recoupling quantities $a$ and $b$ are retained, while the rows $a$ and $b$ are those of
$\mathbf{M}_E$ multiplied by the spin-dependent weight $-S/(S+1)$, as expected for a rank-1 operator, which does not commute with
$\opr{S}^2$ and cannot be represented by a permutation. The recursive algorithm of Ref.~\onlinecite{Ugandi.2023} is
therefore used unchanged except for the final $(N-1, N)$ recoupling step. Unlike $\opr{E}_{pp} = \opr{n}_p$, the diagonal
operator $\opr{T}^{(1)}_{pp,0}$ is not a multiple of the identity and has to be evaluated by the same recursion, but it vanishes
unless $p$ is singly occupied, so only the branches $a$ and $d$ contribute, with the weights $-S/(S+1)$ and $1$.

\bibliography{paper_A}

\end{document}